\RequirePackage[T1]{fontenc}
\documentclass[conference]{IEEEtran}
\usepackage{cite}
\usepackage{amsmath,amssymb}
\usepackage{graphicx}
\usepackage{booktabs}
\usepackage[nocheckfootnote,nocheckfloat]{flushend}
\usepackage{url}
\usepackage[hidelinks]{hyperref}
\expandafter\def\expandafter\UrlBreaks\expandafter{\UrlBreaks
\do\a\do\b\do\c\do\d\do\e\do\f\do\g\do\h\do\i\do\j\do\k\do\l\do\m
\do\n\do\o\do\p\do\q\do\r\do\s\do\t\do\u\do\v\do\w\do\x\do\y\do\z
\do\0\do\1\do\2\do\3\do\4\do\5\do\6\do\7\do\8\do\9}
\makeatletter
\AtBeginDocument{\typeout{LAYOUT-CHECK: paper=\the\paperwidth/\the\paperheight;
text=\the\textwidth/\the\textheight; column=\the\columnwidth;
gap=\the\columnsep; body-size=\f@size; columns=\if@twocolumn2\else1\fi}}
\makeatother
\hypersetup{pdfauthor={Qibai Chen, Haoting Qiu, Mengxiao Qian},pdftitle={Resource-Compatible Elision of Speculative Value Construction for Semantic JSON Decoding}}
\begin{document}

\title{Resource-Compatible Elision of Speculative Value Construction for Semantic JSON Decoding}

\author{
\IEEEauthorblockN{Qibai Chen}
\IEEEauthorblockA{\textit{Independent Researcher}\\
United States\\
\href{mailto:qibaic@alumni.cmu.edu}{qibaic@alumni.cmu.edu}}
\and
\IEEEauthorblockN{Haoting Qiu}
\IEEEauthorblockA{\textit{Independent Researcher}\\
United States\\
\href{mailto:qiu.haot@northeastern.edu}{qiu.haot@northeastern.edu}}
\and
\IEEEauthorblockN{Mengxiao Qian}
\IEEEauthorblockA{\textit{Independent Researcher}\\
United States\\
\href{mailto:qmxresearch@gmail.com}{qmxresearch@gmail.com}}
}

\maketitle

\begin{abstract}

Large language models (LLMs) are widely used to generate JSON outputs for downstream applications. Constraint engines check candidate tokens during generation to ensure that the JSON output satisfies structural and semantic requirements. These checks can temporarily construct partial values and then undo the changes, even when a candidate cannot complete a value or trigger a semantic event. We propose a method that accelerates candidate-token checks by identifying when temporary value construction and its associated undo work can be safely skipped. The method preserves the engine's constraint decisions and resource-limit behavior. We implement and evaluate our method in two constraint engines, MaskForge and OC-Sidememory. On 24 preselected configuration fields from 12 repositories, the method achieves geometric mean speedups of 2.34--3.76 times in processing fixed, complete JSON output sequences. Comparisons use the fastest warmed traversal baseline, selected per instance from implementations without our optimization. With Qwen2.5-Coder-3B-Instruct, our method speeds up full requests by 1.16\(\times\) on CPU compared with native MaskForge. When GPU (Metal) inference runs concurrently with constraint checking, speedups are 1.24\(\times\) for single requests and 1.32\(\times\) for batches of four requests. All 1,025 paired generations produce identical token sequences and output bytes. Capture and imported-membership tasks extend the measured gains to additional runtime semantic relations.

\end{abstract}


\section{Introduction}

Large language models (LLMs) are widely used to generate JSON outputs for tasks such as information extraction and tool calling. These outputs must follow a specified structure and satisfy application-specific constraints. A constraint engine checks candidate tokens and produces a token mask indicating which tokens are allowed. The sampler combines this mask with model scores to select a token, then the engine updates its state. Computing the mask adds latency. Prefix trees, cached parser states, precomputed token classes, and overlap with model inference reduce this cost \cite{ref1,ref2,ref3}.

\begin{figure*}[t]
\centering
\includegraphics[width=\textwidth]{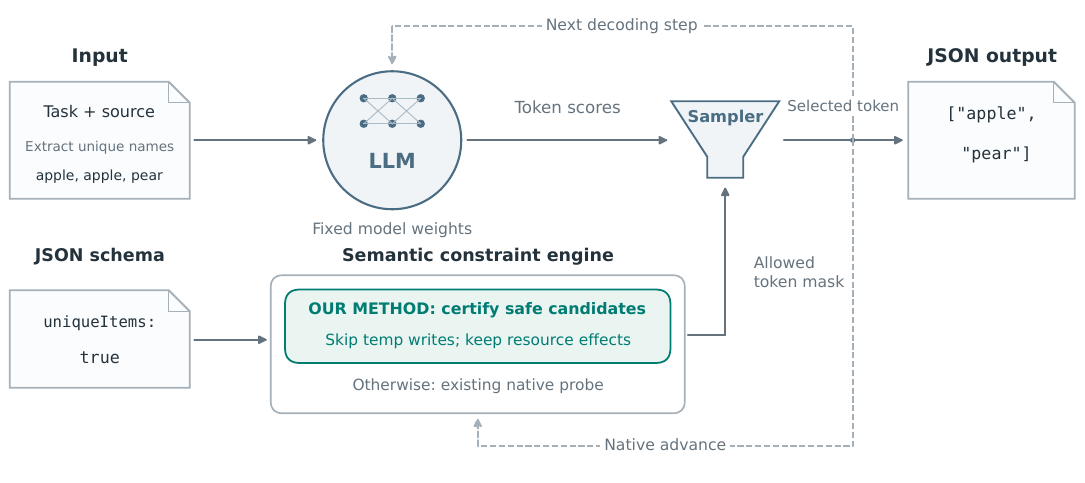}
\caption{System overview for an illustrative extraction task. Green marks our addition inside mask computation: certify completion-free active-builder candidates and omit temporary value writes while preserving native resource effects.}
\label{fig:overview}
\end{figure*}

Semantic JSON constraints depend on generated values. For example, enforcing \texttt{uniqueItems} requires remembering earlier array values. Equality constraints require a later field to match an earlier value; imported-membership constraints require a value to belong to a supplied catalog. These rules need partial strings, stored values, histories, and undo records \cite{ref4,ref5}. Candidate checks (probes) can temporarily update this state, then restore it before testing another candidate.

Consider a string array that forbids duplicates, with generated prefix \texttt{["apple","apple}. A candidate token containing only \texttt{s} extends the unfinished second string. A closing quote completes the duplicate \texttt{apple} and must be rejected. Both candidates require character checks, but only the quote completes a value for the uniqueness check. Even for the \texttt{s} candidate, the original engine may temporarily append the character to the string and then undo the change. This restores the starting state so other candidates can be checked independently. Sharing common prefixes reduces repeated checks, but these temporary writes and undo operations can remain.

\begin{figure*}[t]
\centering
\includegraphics[width=\textwidth]{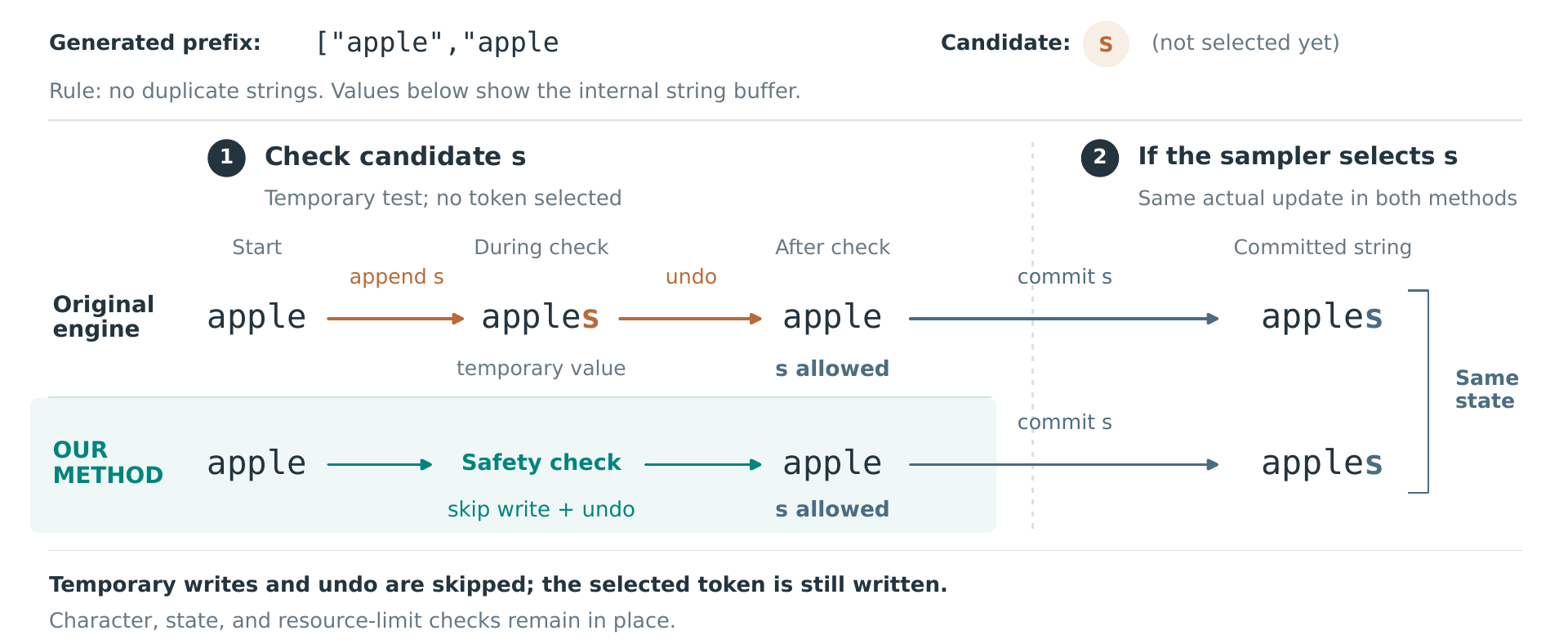}
\caption{Candidate checking versus selected-token updates, illustrated with an OC string buffer under \texttt{uniqueItems}. Left: the native check appends \texttt{s} and undoes the change; our method omits the temporary writes and undo records. Right: if \texttt{s} is selected, both methods update the string to \texttt{apples}. OC retains required reservations; MaskForge requires sufficient existing capacity.}
\label{fig:1}
\end{figure*}

Our method accelerates candidate checks by safely skipping unnecessary temporary value construction and undo work. It checks candidate contents, parsing state, and resource limits to certify that the candidate stays inside an unfinished string and triggers no semantic event. These conditions form a completion-free certificate. Selected tokens use the original state update; model weights and sampling remain unchanged.

The optimization also preserves the engine's memory-limit checks. Temporary checks can leave memory allocated after their changes are undone, and the engine may count that memory toward its limit later. Skipping the allocation could change whether the engine later reports a memory-limit error. Our method skips unnecessary string writes while preserving the required memory allocation behavior. If this cannot be done safely, it uses the original checking procedure.

We implement the method in MaskForge (MF) and OC-Sidememory (OC) and evaluate 24 preselected configuration fields from 12 public repositories with Qwen and SmolLM2 tokenizers. Complete JSON output replays achieve geometric mean speedups of 2.34--3.76 times over the fastest warmed traversal baseline. Full requests with Qwen2.5-Coder-3B-Instruct improve over native MaskForge by 1.16\(\times\) on CPU. With GPU (Metal) inference concurrent with constraint checking, speedups are 1.24\(\times\) for single requests and 1.32\(\times\) for batches of four requests. Supplemental capture and imported-membership tasks use Model Context Protocol (MCP) SDK fixtures and CycloneDX catalogs. We also compare with input-specific \texttt{const} and \texttt{enum} specialization. All 1,025 paired generations have identical token sequences and output bytes. Resource-boundary tests compare errors and accounting with the native engines.

\section{Background and Related Work}

We build on the existing open-source engines MaskForge and OC-Sidememory \cite{ref4,ref5}, which provide semantic observers, token traversal, resource limits, and rollback. Our patches extend their mask-probe paths with an active-builder certificate and engine-specific preservation of required resource effects.

XGrammar separates tokens that can be checked independently of parser context from tokens requiring runtime stack interpretation, and overlaps grammar computation with GPU inference \cite{ref1}. XGrammar-2 adds dynamic structural dispatch, reuse across grammars, adaptive mask caching, and just-in-time compilation \cite{ref2}. LM Format Enforcer combines character-level parsers with a tokenizer trie and includes a shortcut for free JSON strings \cite{ref3}. Our certificate removes speculative semantic-value writes that remain after lexical filtering, shared traversal, and cache reuse.

LMQL compiles output constraints and program control flow into an inference procedure \cite{ref6}. IterGen supports semantic-aware generation with grammar-symbol backtracking \cite{ref7}. llguidance documents parameterized grammar rules for finite uniqueness and counters \cite{ref8}. Decode-Time Grammars instantiates grammar fragments from runtime environments to restrict available references \cite{ref9}. SEM-CTRL enforces context-sensitive constraints through Answer Set Grammars and token-level search \cite{ref10}. 

MaskForge implements canonical uniqueness, counted containment, undo logs, shared token traversal, slice certificates, resource preflight, and speculative elision \cite{ref4}. At the pinned source revision, its observer certificate returns \texttt{Unknown} when a canonical item builder is active, forcing exact fallback. Our certificate enables completion-free admission in that state and preserves the native resource effects of the omitted construction. OC-Sidememory supplies canonical equality, same-object captures, imported value membership, and reversible semantic state \cite{ref5}.

\section{Method}

\subsection{Placement in the decoding loop}

The model and constraint engine share a fixed vocabulary. The engine binds the output schema and maintains the state of the generated prefix. It returns a token mask indicating which candidates are allowed. The sampler combines this mask with model scores to select the next token. Our method changes candidate checking; selected tokens retain the original state update (\texttt{advance}). Figures~\ref{fig:overview} and~\ref{fig:1} show where the optimization runs and which temporary writes it removes.

\subsection{Certifying completion-free candidates}

The structural engine first checks whether the candidate is allowed by the grammar. Our method then checks whether temporary value construction and undo work can be safely skipped. It examines the current parser state and the candidate's bytes. The parser must be inside an unfinished string at a UTF-8 character boundary. The candidate must be complete valid UTF-8 and contain no control byte, double quote, or backslash. It therefore neither ends the string nor starts an escape sequence. Cursor offsets must not overflow, and decoded-value length must remain within the native limit.

In the supported state, these conditions establish that no value is completed and no semantic observer is notified. Combined with native resource checks, they form a completion-free certificate.

Certified candidates avoid temporary writes to decoded-byte or canonical-value storage and the corresponding undo records. The journal is an undo log that records the information needed to restore the parser after a temporary candidate check. Native character and budget checks are retained.

Algorithm~1 computes mask \(M\) from session \(s\); lines 4--6 implement our optimization.

\noindent\begin{minipage}{\columnwidth}
\small
\hrule
\smallskip
\textbf{Algorithm 1. Resource-compatible mask computation}
\par\smallskip
\begin{tabular}{@{}r@{\quad}l@{}}
1 & \(M\gets\emptyset\) \\
2 & \textbf{for each} native structural candidate \(t\) \textbf{do} \\
3 & \quad Retain native mask-budget checks and schedule \\
4 & \quad \textbf{if CertifyCompletionFree}\((s,t) = \mathrm{Proved}\) \textbf{then} \\
5 & \qquad \textbf{PreserveNativeResourceEffects}\((s,t)\) \\
6 & \qquad Add \(t\) to \(M\); omit value writes and undo \\
7 & \quad \textbf{else} \\
8 & \qquad \(M[t]\gets\textsc{NativeProbeAndRestore}(s,t)\) \\
9 & \textbf{return} \(M\) \\
\end{tabular}
\par\smallskip
Unknown uses native fallback; native errors propagate.
Selected tokens retain native advance.
\par\smallskip\hrule
\end{minipage}
\par\smallskip

\textsc{CertifyCompletionFree} checks the conditions above and the engine-specific resource rules in Section~III-D. \textsc{PreserveNativeResourceEffects} preserves the required memory allocation behavior.

\subsection{Preserving resource effects after rollback}

Undoing a candidate check restores the string's contents, but memory allocated for a temporary append can remain reserved. The retained capacity can affect later memory-limit checks.

In OC, a string completed during normal generation can move its buffer into an undo record, where the engine counts its capacity toward retained storage. We preserve this reservation and later charge while omitting the temporary append and its undo records.

The journal limits the number of undo records. In OC's ordinary-string path, each byte adds two records: one for the parser state and one for the previous string length. Before each byte, the native parser checks that the journal can hold sixteen additional records. For a candidate of \(n>0\) bytes, the largest check occurs before the last byte, after \(2(n-1)\) records have been added:

\begin{equation}
J_{\mathrm{needed}} = J_{\mathrm{current}} + 2(n-1) + 16,
\label{eq:journal}
\end{equation}
Here \(J_{\mathrm{current}}\) counts records before the candidate check, and \(J_{\mathrm{needed}}\) is the largest required journal budget. The native path adds \(2n\) records, but its checks require the larger threshold.

The equivalence contract covers allowed-token masks, native errors and their order, parser/observer state, rollback availability, and retained-storage accounting. It applies across repeated probes and supported advance, rollback/replay, and reset operations. Logical limits include value/document bytes, candidate/work budgets, journal/undo entries, equality checks, live/retained semantic storage, and mask scratch where exposed. OC preserves buffer growth and its later charge; MaskForge requires sufficient existing capacity. Section~III-D gives the corresponding checks.

\subsection{Engine-specific realizations}

OC applies the certificate during candidate filtering. For a candidate of \(n\) bytes, let \(p\) hold the unfinished decoded string. Checks require that the cursor offset plus \(n\) does not overflow, \(|p|+n\) fits the value-length limit, and \eqref{eq:journal} fits the journal budget. For \(n>0\), \texttt{p.try\_reserve\_exact(n)} reserves sufficient capacity without appending bytes or creating undo records. Empty candidates require no reserve. Adaptive dispatch uses native stock outside the supported open-string state.

MaskForge instead requires sufficient capacity already to be available in its internal stores. The optimized path handles direct strings in a root \texttt{uniqueItems} array. The parser must have one open, non-key string frame at a UTF-8 boundary, with no active \texttt{contains} observer. Let \(m\) be the largest token length in bytes in the safe slice. The canonical-value arena, builder undo store, and structured undo store have used lengths \(a,u,v\) and capacities \(C_a,C_u,C_v\). The checks require

\[
\begin{aligned}
a+m &\leq \min(C_a,2^{32}-1),\\
u+m &\leq C_u,\\
v+2m &\leq \min(C_v,B_{\mathrm{undo}}),
\end{aligned}
\]
Here \(B_{\mathrm{undo}}\) is the native undo-entry limit. The inequalities ensure that all candidates in the slice fit without growing these stores. Document bytes plus \(m\), live canonical plus builder storage, and retained session storage must also fit their budgets. The native lexical check must admit the safe slice, and mask-wide work and scratch limits must hold before selection. This path performs no reservation. Scalar-limited residuals, nested values, wrappers, and other observer combinations use native traversal.

\section{Experimental Design}

\subsection{Workloads and source units}

The primary panel for MaskForge and OC-Sidememory contains 24 preselected configuration fields from 12 public repositories: Next.js, Nuxt, React, Vitest, Rollup, typescript-eslint, Prettier, Svelte, Angular, webpack, TypeScript, and Vite. The fields are evenly divided among path, name, and reference groups, with at most three fields per repository. We retain the original contents, yielding 21 distinct inputs across 24 fields. The task extracts and deduplicates original source fields under a task-defined uniqueItems schema. Six source-derived nested controls and six constructed boundary controls are reported separately.

The supplemental OC panel contains five ID-correlation projections from official MCP Python and TypeScript SDK fixtures \cite{ref11,ref12} and eight dependency-edge projections from the bills of materials (BOMs) of four CycloneDX projects \cite{ref13}. The MCP panel captures an earlier id and constrains a later toolUseId in a flat object; the five records contain four distinct IDs and two SDK source clusters. It exercises the engine's existing same-object capture API. The BOM panel contains two selected edges per project and uses each full immutable component/service catalog, with 63--904 IDs. Four constructed controls cover Unicode, escapes, empty strings, and numbers.

The artifact records the original fixture values and dependency edges with pinned public source provenance.

\subsection{Implementations and controls}

The artifact records fixed engine revisions. Component tests use the full tokenizer vocabularies of Qwen (151,936 IDs) and SmolLM2 (49,152 IDs).

MaskForge has four arms: upstream adaptive masking, forced exact-trie traversal, unchecked construction elision, and our compatible optimization. OC has stock masking, cached longest-common-prefix traversal, cached compressed branch-radix traversal, our compatible optimization, and a version without adaptive dispatch. The unchecked MaskForge arm omits the resource-compatibility guards.

For each component instance, we define the fastest warmed traversal baseline as the lowest-median eligible arm: upstream or exact trie in MaskForge, and stock, cached LCP, or cached radix in OC. Selection and reported timing use the same ten rounds. We also report fixed controls: exact trie for MaskForge and cached branch radix for OC, held constant across instances and tokenizers. Ordinary arms include prefix sharing and cache reuse and qualify through mask agreement under nonbinding default budgets. Resource-boundary comparisons use native stock as the behavioral oracle.

\subsection{Component timing and inference}

Each arm performs ten warmed replays of complete JSON outputs from fresh sessions. Arms rotate execution order; replays include masks, native advance, and end-of-sequence (EOS) checks. Static traversal plans are reused; vocabulary, compilation, and binding are measured separately as setup. The main component study has 1,440 round jobs over 36 records (24 fields and 12 controls), two tokenizers, and two engines. The supplement has 340 four-arm jobs over 17 records and two tokenizers.

All generation uses the Q4\_K\_M GGUF version of Qwen2.5-\allowbreak Coder-\allowbreak 3B-\allowbreak Instruct. The artifact records the exact model filename and full SHA256 in \path{data/environment.json}. Inference uses llama-cpp-python 0.3.36, temperature 0.7, top-k 40, and top-p 0.95. The CPU experiments use four model threads and no GPU offload. The primary panel uses ten fixed seeds and a 512-token cap; supplemental generation uses five fixed seeds and a 192-token cap. Both use a 2,048-token context per request.

The machine is an Apple M5 Pro system with 24 GiB unified memory. GPU (Metal) inference offloads all 37 offloadable layers. Masks and sampling remain on the CPU. We test one request (B1), serially or with overlap, and fixed batches of four (B4) with overlap. B4 uses one model and one shared batched context, with four independent semantic sessions and random number streams; each batch runs to completion. Mask work overlaps model forward execution through a dedicated native-engine worker. Overlap is measured through host-task intervals.

Each MaskForge CPU or GPU (Metal) configuration has 240 off/on pairs. OC contributes 65 CPU pairs across the two supplemental families, totaling 1,025 pairs and 2,050 actual generations. Inputs and sampling seeds are paired across arms, whose order alternates by round.

\subsection{Metrics and correctness}

For components and main-panel requests, we divide each instance's baseline median by its optimized median, then report an equal-instance geometric mean. For supplemental requests, we take geometric means of paired off/on ratios within records, then equally across records in each family. Savings average instance-median differences for main requests and paired differences for supplemental requests. Ninety-five percent intervals use 10,000 bootstrap draws clustered by 12 repositories for the main panels, four projects for import, and six cohort groups for B4 throughput. Capture reports Python and TypeScript SDK aggregates alongside the five-record estimate. Seeds and repetitions are nested within source units.

We measure request latency in fresh constraint sessions from prompt processing through EOS and output assembly; shared model/schema setup precedes timing and content scoring follows. Requests compare native stock off with compatible on. Supplementary source sensitivity recomputes the original estimator after removing each repository or import project; per-source estimates retain the original instance weights.

Correctness checks compare full-vocabulary bitsets, repeated masks, EOS and lifecycle state, accepted and rejected advances, typed errors, retained storage, and supported rollback/replay behavior. Independent native hash states can produce different retained capacities, so correctness builds clone hash states across paired OC sessions; timing uses randomized hashing. This harness correction preceded the panel freeze and all formal timing. The component suite includes 144 instance checks and 945 small-vocabulary API comparisons across 13 fixtures. Supplemental checks add 11,102 full-mask comparisons, 374 initial-budget pairs, and 102 equality-budget pairs.

\section{Results}

\subsection{Complete component replay}

\begin{table}[t]
\caption{Complete component replay on the main panel.}
\label{tab:1}
\centering
\footnotesize
\begin{tabular*}{\columnwidth}{@{\extracolsep{\fill}}lrrrrr@{}}
\toprule
Vocab. / engine & Speedup & Fixed & 95\% CI & \shortstack{Saving\\(ms)} & \shortstack{Repos\\improved} \\
\midrule
Qwen / MF & 2.34\(\times\) & 2.34\(\times\) & 1.71--3.07 & 511 & 10/12 \\
Qwen / OC & 2.41\(\times\) & 2.41\(\times\) & 2.16--2.69 & 575 & 12/12 \\
Smol / MF & 3.76\(\times\) & 3.77\(\times\) & 2.88--4.93 & 251 & 12/12 \\
Smol / OC & 2.63\(\times\) & 2.63\(\times\) & 2.40--2.86 & 214 & 12/12 \\
\bottomrule
\end{tabular*}
\par\smallskip
\begin{minipage}{\columnwidth}\footnotesize Fixed: exact trie for MF, cached branch radix for OC. Other columns use the fastest warmed traversal baseline. CIs resample 12 repositories. Savings average 24 fields; repository gains compare summed field medians.\end{minipage}
\end{table}

\begin{figure*}[t]

\centering

\includegraphics[width=\textwidth]{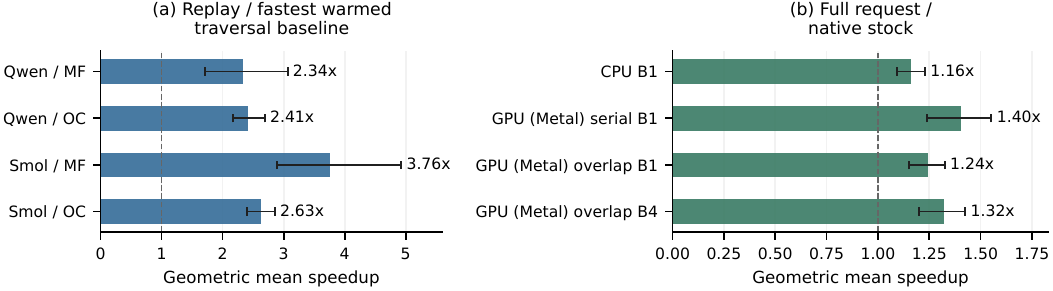}

\caption{Main component and actual-generation results with source-cluster 95\% intervals. Component replays use the fastest warmed traversal baseline; full requests use native stock.}

\label{fig:2}

\end{figure*}

MaskForge achieves 2.34--3.76\(\times\) and OC-Sidememory 2.41--2.63\(\times\) geometric mean speedups over the fastest warmed traversal baseline (Table~\ref{tab:1}; Fig.~\ref{fig:2}). The Qwen/MaskForge configuration improves aggregate latency in 10 of 12 repositories and has a maximum primary-field latency regression of 0.24\%. The other three configurations improve all 12 repository aggregates.

Leaving out one repository at a time gives component point-estimate ranges of 2.08--2.43\(\times\), 2.29--2.45\(\times\), 3.33--3.88\(\times\), and 2.54--2.67\(\times\), in Table~\ref{tab:1} row order. The artifact lists the per-source estimates and every omitted-source result.

\begin{figure*}[t]

\centering

\includegraphics[width=\textwidth]{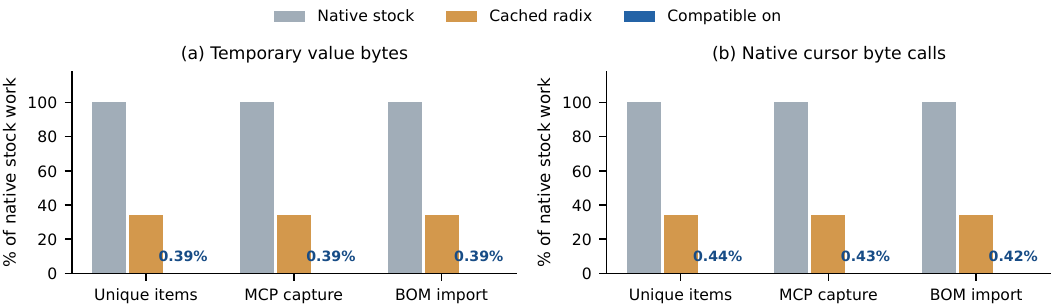}

\caption{Diagnostic replays of Qwen source traces, normalized to native stock, measure temporary value-byte writes and cursor-byte calls during mask probes. Blue labels show each optimized fraction, making sub-percent residual work visible.}

\label{fig:3}

\end{figure*}

The MaskForge ablation identifies resource compatibility as essential. The resource-incompatible diagnostic arm records panel geometric mean ratios of 66.90\(\times\) with Qwen and 157.41\(\times\) with SmolLM2 against each instance's fastest warmed traversal baseline, while missing a native error in a low-canonical-budget control. The compatible arm achieves the gains in Table~\ref{tab:1}. Unchecked elision bypasses the no-growth and work/scratch guards, enabling the same slice path in additional states. For the Qwen Next.js field \texttt{p01}, the unchecked and compatible arms select that path at 296 and 222 mask states, respectively. In a separate five-replay state-cost diagnostic, the 74 unchecked-only states account for 24.99\% of native mask time and 95.81\% of compatible mask time (median per-replay shares). Native fallback at these states therefore dominates the compatible arm's remaining cost. In OC, disabling adaptive dispatch still yields 2.42\(\times\) with Qwen and 2.63\(\times\) with SmolLM2, preserving the construction-elision gains.

\subsection{Actual CPU and GPU (Metal) generation}

\begin{table}[t]
\caption{Full-request performance against native stock.}
\label{tab:2}
\centering
\footnotesize
\begin{tabular*}{\columnwidth}{@{\extracolsep{\fill}}lrrrr@{}}
\toprule
Request / engine & Pairs & Speedup & 95\% CI & \shortstack{Saving\\(ms)} \\
\midrule
CPU & 240 & 1.16\(\times\) & 1.09--1.23 & 519 \\
GPU (Metal) serial B1 & 240 & 1.40\(\times\) & 1.24--1.55 & 517 \\
GPU (Metal) overlap B1 & 240 & 1.24\(\times\) & 1.15--1.32 & 257 \\
GPU (Metal) overlap B4 & 240 & 1.32\(\times\) & 1.20--1.42 & 549 \\
CPU capture / OC & 25 & 1.31\(\times\) & --- & 289 \\
CPU import / OC & 40 & 1.64\(\times\) & 1.57--1.68 & 1317 \\
\bottomrule
\end{tabular*}
\par\smallskip
\begin{minipage}{\columnwidth}\footnotesize Main rows use MaskForge (MF): 240 pairs each, ratios of instance medians. OC capture/import: 25/40 pairs, within-record geometric means of paired ratios. CIs resample source clusters; capture is described by its two SDK aggregates in Section~V-C.\end{minipage}
\end{table}

With MaskForge, CPU generation improves by 1.16\(\times\), saving a mean 519 ms per instance (Table~\ref{tab:2}). GPU (Metal) speedups are 1.40\(\times\) for serial B1, 1.24\(\times\) for overlapping B1, and 1.32\(\times\) for overlapping B4. Speedups persist when inference hides part of mask computation. Throughput for completing fixed B4 batches improves by 1.44\(\times\), with a six-group cluster interval of 1.28--1.58.

Leave-one-repository-out request estimates range from 1.14--1.17\(\times\) on CPU, 1.21--1.25\(\times\) for GPU (Metal) overlap B1, and 1.29--1.35\(\times\) for GPU (Metal) overlap B4.

Amortized over generated tokens including EOS, median per-request mask cost falls from 16.1 to 7.0 ms/token, while model-forward cost remains approximately 14.7 ms/token. EOS contributes a mask call but no forward pass; prefill is accounted for separately. The median per-request mask share drops from 23.0\% to 9.3\%. Native masking is therefore comparable to the amortized model-forward cost on this CPU configuration.

All paired token sequences and output bytes match. Every pair reaches EOS and satisfies the evaluated JSON semantic constraint. Main-panel strict source-content correctness is unchanged between arms: CPU 234/240; GPU (Metal) serial B1 232/240, overlap B1 232/240, and overlap B4 233/240. The supplemental families achieve 65/65 strict matches. Generated traces additionally contribute 10,033 full-mask comparisons for the CPU main panel, 29,518 for GPU (Metal), and 2,606 for the supplement.

\subsection{Capture and imported membership}

\begin{table}[t]
\caption{OC replay on capture and imported membership.}
\label{tab:3}
\centering
\footnotesize
\begin{tabular*}{\columnwidth}{@{\extracolsep{\fill}}lrrrr@{}}
\toprule
Family / vocabulary & $N$ & Speedup & 95\% CI & \shortstack{Saving\\(ms)} \\
\midrule
Qwen capture & 5 & 2.42\(\times\) & --- & 105 \\
Qwen import & 8 & 3.13\(\times\) & 2.95--3.32 & 591 \\
Smol capture & 5 & 2.72\(\times\) & --- & 35 \\
Smol import & 8 & 3.38\(\times\) & 3.24--3.52 & 227 \\
\bottomrule
\end{tabular*}
\par\smallskip
\begin{minipage}{\columnwidth}\footnotesize Compared with the fastest warmed traversal baseline. Capture is reported by SDK in the text; import CIs resample four source projects.\end{minipage}
\end{table}

Table~\ref{tab:3} reports OC component results. Actual CPU capture and import requests improve by 1.31\(\times\) and 1.64\(\times\), respectively, with all paired outputs identical and strictly correct. Capture comprises three Python SDK fixtures and two TypeScript SDK fixtures. Their respective component gains are 2.42\(\times\) and 2.41\(\times\) with Qwen, and 2.71\(\times\) and 2.73\(\times\) with SmolLM2. Full capture requests improve by 1.31\(\times\) and 1.31\(\times\), respectively.

Leaving out one import project gives component estimates of 3.06--3.20\(\times\) with Qwen and 3.33--3.43\(\times\) with SmolLM2, and request estimates of 1.63--1.67\(\times\).

\subsection{Mechanism analysis}

Figure~\ref{fig:3} shows a post hoc mechanism diagnostic from instrumented replays of source traces; latency measurements use the uninstrumented build.

Relative to cached radix, supplemental value writes decrease by 98.86\% with Qwen and 99.45\% with SmolLM2, using byte-weighted aggregates over frozen source traces. More than 99.99\% of successful certificates in these families occur in value contexts rather than object-key contexts. Across 106 native/on trace pairs, semantic-event processing counts match. 

For capture, arithmetic mean mask time changes from 386 to 93 ms; for import, from 1,690 to 366 ms. Prefill and model forward times remain approximately unchanged. 

After approximately 99\% of temporary value writes are elided, the remaining mask work includes lexical and effect checks, resource preflight, capacity preservation, mask assembly, and native boundary probes. The Qwen import diagnostic records 50,761,416 reserve API calls and 2,976 bytes of net capacity growth over the selected source traces.

\subsection{Functional alternatives and negative controls}

With a known request ID, const specialization implements an input-specific capture rule. Under the measured setup-plus-first-plus-warm cost model, it is faster even for a single request; compilation takes 46--53 ms.

For imported BOM catalogs, enum specialization has much lower warmed mask cost, but compilation takes 2.17--41.70 s in the evaluated OC compiler. A cost model using measured setup, first-use, and warmed costs under the observed cache conditions places the reuse crossover between 13 and 184 requests across records. Stable, repeatedly reused finite catalogs can favor enum specialization.

\begin{table}[t]
\caption{OC negative controls.}
\label{tab:4}
\centering
\footnotesize
\begin{tabular*}{\columnwidth}{@{\extracolsep{\fill}}lrrrr@{}}
\toprule
Control & \shortstack{Baseline\\($\mu$s)} & \shortstack{Stock\\($\mu$s)} & \shortstack{On\\($\mu$s)} & Increase \\
\midrule
Qwen / empty & 1.54 & 2.12 & 2.10 & 36.84\% \\
Smol / empty & 6.29 & 11.67 & 11.60 & 84.46\% \\
Qwen / numeric & 16.02 & 18.10 & 17.31 & 8.06\% \\
\bottomrule
\end{tabular*}
\par\smallskip
\begin{minipage}{\columnwidth}\footnotesize Compared with the fastest warmed traversal baseline. Times are in microseconds.\end{minipage}
\end{table}

The OC empty-array controls remain close to native stock but slower than the fastest warmed traversal baseline (\mbox{Table~\ref{tab:4}}). The numeric control is also slower than radix. MaskForge's nested controls use native fallback and remain approximately at native speed.

\subsection{Reproducibility artifact}

The artifact at \url{https://github.com/research-repo-bai/semantic-json-elision} provides engine patches, pinned revisions, inputs, prompts, seeds, drivers, and per-round measurements. Using \texttt{python3 reproduce.py}, the checklist is: (1) \texttt{verify} for CPU-only hash and paired-output checks; (2) \texttt{results} for statistics, including source sensitivity; (3) paired-build budget-boundary checks; and (4) feature-free builds before CPU or GPU (Metal) timing. \texttt{README.md} specifies the expected boundary outcomes and included setup costs; \texttt{data/environment.json} pins the model and runtime.

\section{Scope and Limitations}

The workload panel comprises configuration-field extraction, SDK ID correlation, and BOM dependency-edge projections. MaskForge covers direct-string uniqueness in root arrays; capture and imported membership are evaluated in OC. A next step is capacity-preserving reservation for MaskForge active builders, alongside its mask-work and scratch checks, to extend certificate coverage.

Compatibility evidence combines source-level reasoning with finite differential tests of full masks, errors, logical budgets, retained storage, and supported rollback operations. Resource equivalence is defined over native logical limits; physical allocator-failure timing is outside this model.

\section{Conclusion}

We accelerate semantic JSON decoding by skipping unnecessary temporary value construction during candidate-token checks. The certificate accounts for both semantic completion and the resource effects of the omitted work. Complete component replays improve by 2.34--3.76\(\times\) over the fastest warmed traversal baseline. With the 3B model on Apple M5 Pro, full requests improve over native MaskForge by 1.16\(\times\) on CPU. With overlapping GPU (Metal) inference, our method yields 1.24\(\times\) for B1 and 1.32\(\times\) for B4, with identical paired outputs. Preserving resource effects makes construction elision effective alongside shared traversal, cache reuse, and overlapped model execution.

\section*{Acknowledgment}

The authors led the research and retain full responsibility. OpenAI Codex assisted with research and manuscript preparation.


\end{document}